\documentclass[manuscript,nonacm]{acmart}

\usepackage{booktabs}
\usepackage{amsmath}
\usepackage{amsfonts}
\usepackage{xspace}
\usepackage{enumitem}
\usepackage{listings}
\lstdefinestyle{prompt}{basicstyle=\footnotesize\ttfamily, columns=fullflexible, keepspaces=true,
  breaklines=true, breakindent=0pt, breakatwhitespace=true, frame=single, framerule=0.3pt,
  xleftmargin=4pt, xrightmargin=4pt, aboveskip=4pt, belowskip=8pt, showstringspaces=false,
  upquote=true, extendedchars=true,
  literate={->}{{->}}2 {—}{{---}}1 {’}{{'}}1 {‘}{{`}}1 {“}{{``}}1 {”}{{''}}1}

\newcommand{\ours}{\textsl{Priori}\xspace}

\input{results_macros}

\makeatletter
\newcommand{\Rp}[1]{\ensuremath{p
  \ifcsname result@#1\endcsname
    \expandafter\Rp@go\csname result@#1\endcsname
  \else = \R{#1}\fi}}
\def\Rp@go#1{\expandafter\Rp@chk#1\@nil}
\def\Rp@chk#1#2\@nil{\if#1< <#2\else =#1#2\fi}
\makeatother

\setcopyright{none}
\acmConference[CHI '27]{CHI Conference on Human Factors in Computing Systems}{2027}{}
\acmYear{2027}
\copyrightyear{2027}

\begin{document}

\title[Cognitive Enablers: Toward Interfaces that Empower Users to \\Notice and Contest Hidden AI Defaults of Their Own Volition]{Cognitive Enablers: Toward Interfaces that Empower Users to Notice and Contest Hidden AI Defaults of Their Own Volition}

\author{Steven Molotnikov}
\authornote{Equal contribution.}
\affiliation{%
  \institution{Cosmos Institute}
  \country{USA}
  }
  
\author{Cathy Mengying Fang}
\authornotemark[1]
\affiliation{%
  \institution{MIT Media Lab}
  \country{USA}
  }
  
\author{Pattie Maes}
\affiliation{%
  \institution{MIT Media Lab}
  \country{USA}
  }
\renewcommand{\shortauthors}{Molotnikov and Fang et al.}

\begin{abstract}

LLM assistants routinely resolve what humans leave unspecified, invisibly embedding normative assumptions, framings, and values into fluent responses. Consequently, users with limited time and attention default to accepting outputs with underlying decisions they would have otherwise challenged. Existing interventions combat this overreliance through friction, coercing engagement at the expense of user satisfaction. As an alternative to this tradeoff, we instead focus on lowering the cost of contestation through ``cognitive enablers'': oversight interfaces that empower users to exercise judgment of their own volition. We introduce \ours, an interface that surfaces a model's high-level choices alongside actionable alternatives in a dedicated sidebar. In our study (N=\R{n.total}), participants felt a greater sense of autonomy and agency in how they interacted with the AI, while reporting no additional mental effort and a clear preference for the interface over base chat. These findings suggest meaningful oversight can emerge from accessible agency rather than engineered friction.

\end{abstract}



\maketitle

\section{Introduction}

People are increasingly turning to large language models for help in their thinking~\cite{chatterji2025people}. However, unlike traditional decision-support systems which require well-defined inputs, large language models are capable of producing fluent outputs from vague instructions~\cite{tamkin2022task}. This is part of their apparent magic, enabling them to act as general-purpose assistants across a wide array of tasks. Yet resolving these ambiguities embeds invisible assumptions into the text, centralized and often normative judgments shaped by safety policies, constitutions, and post-training pipelines~\cite{huang2025values, bai2022constitutional,bai2022training}. 

In 2024, one such default drew widespread backlash when Google's Gemini image model produced historically inaccurate and overly diverse images, including female popes and people of color in Nazi uniforms~\cite{aljazeera2024Geminiimagebacklash}.  Most defaults, however, flow into millions of everyday outputs unnoticed. Few users have ever asked ChatGPT to ``delve'' into anything, yet the word appears in the abstracts of thousands of peer-reviewed articles~\cite{kobak2025delve}. Ask a model to draft a response and it will choose not just the phrasing but the balance of evidence and what to foreground or omit, making normative judgments that would have otherwise been the user's own~\cite{williams2026biased}.

A vast literature documents overreliance and deference to these \textit{hidden defaults}~\cite{bansal2021does, padmakumar2026offloading, shaw2026thinking}. Similar to the way in which social media has shaped humanity's information environment, unexamined defaults subtly steer individual reasoning and reshape the user's \textit{intelligence environment}~\cite{vallier2025intelligenceEnvironments}. AI-assisted writing has been shown to flatten the stances people express in argumentative essays and to alter their criteria and scores in peer reviews \citep{abdulhai2026llms}. These influences are especially difficult to detect for users less familiar with a given system's idiosyncrasies~\citep{russell2025people}. Furthermore, models may default to excessively validating users' beliefs at the expense of truthfulness~\cite{ibrahim2026training}, reinforcing users' beliefs~\cite{sharma2024sycophancy} and fostering social sycophancy~\cite{ cheng2025socialSycophancy}, and distorting relational dynamics~\cite{kirk2025socioaffective} and attitudes on societal issues~\cite{williams2026biased}. While modern LLMs have the ability to generate thousands of tokens in seconds, humans have a limited cognitive budget to read responses, notice assumptions, and articulate corrective feedback. Well-intentioned strategies like Overton pluralism~\cite{sorensen2024pluralism}, aiming to reduce offloading to these defaults by representing diverse perspectives, often inflate response lengths and only exacerbate this problem.

A conventional response in human--AI interaction research is to attribute this failure of human oversight to a lack of vigilance on the part of the user, and thus introduce friction: warnings, delays, and cognitive forcing functions to compel engagement~\cite{bucinca2021cognitiveForcing}. In essence, these interventions penalize overreliance by artificially raising the cost of uncritically accepting an output, enforcing scrutiny at the expense of user satisfaction. As a result, these interventions face severe limitations outside of user studies, where unlike captive participants, real-world users can simply switch to less demanding alternatives when they are unhappy.

We start from a fundamentally different premise, following work that models human reliance as a resource-rational cost-benefit calculation~\cite{lieder2020resource,vasconcelos2023explanations}. In standard chat interfaces, contesting an output imposes immense cognitive overhead with uncertain reward, while accepting an output is nearly free. This leads to \textbf{deference by design}~\cite{molotnikov2026deference}, where disengagement becomes a \emph{rational} response to the interaction.

\begin{figure}[t]
  \centering
  \includegraphics[width=1.0\linewidth]{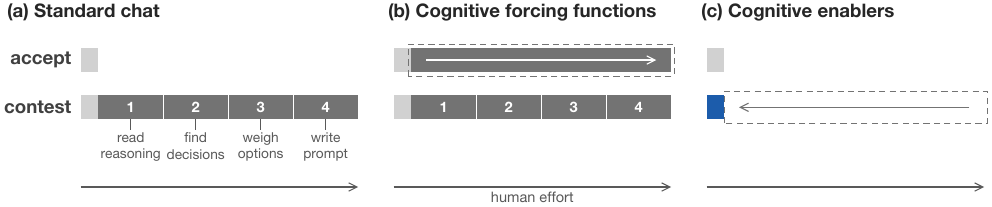}
  \caption{\textbf{Two ways to close the effort gap between accepting and contesting an AI response.}
  (a)~In standard chat, accepting costs one click while contesting requires reading the reasoning, finding the implicit decisions, weighing alternatives, and writing a new prompt.
  (b)~Cognitive forcing functions aim to raise the cost of acceptance with engineered friction so that it matches the cost of contestation.
  (c)~Cognitive enablers instead aim to lower the cost of contestation to match the cost of acceptance.}
  \Description{Three panels with an accept bar and a contest bar measured on a shared human-effort axis. In standard chat, the accept bar is a single short block and contest is a long four-segment bar. Under cognitive forcing functions, a dashed extension with a rightward arrow stretches the accept bar to the length of the contest bar. Under cognitive enablers, the contest bar shrinks to a single short block matching the length of the accept bar.}
  \label{fig:effort-asymmetry}
\end{figure}

Therefore, rather than relying on coercive friction as a solution, we investigate an alternative paradigm: lowering the cost of contestation. We aspire to design \textbf{cognitive enablers}---systems designed to empower users to exercise judgment of their own volition (Figure~\ref{fig:effort-asymmetry}).
We instantiate this vision through \ours, an interface that extracts the high-level defaults that may impact downstream judgments, and surfaces each default with its counterfactuals as easily contestable choices in a sidebar.

This paper makes the following contributions: 
\begin{enumerate} 
\item \textbf{We propose an alternative to the engagement--satisfaction tradeoff.} We reframe AI overreliance as a structural consequence of interfaces and user incentives, and present ``cognitive enablers'', which pursue meaningful human oversight by lowering the cost of contestation rather than taxing users with friction. 
\item \textbf{We design and implement \ours, one such cognitive enabler that incentivizes users to exercise deeper oversight over model generations:} \ours extracts the implicit reasoning choices behind each model response and renders them as non-blocking, actionable sidebar cards with concrete counterfactual alternatives.
\item \textbf{We evaluate the \ours interface via a user study ($N = \R{n.total}$), demonstrating an increase in both perceived oversight and user preference for \ours compared to a plain chat interface on first exposure.} We show that surfacing choices increases perceived ability to control and contest the model response without excessive and undesired self-reported mental effort. Users decisively prefer the actionable interface over a standard chat interface for future interactions. 
\end{enumerate}

\begin{figure}[b]
  \centering
  \includegraphics[width=0.8\linewidth]{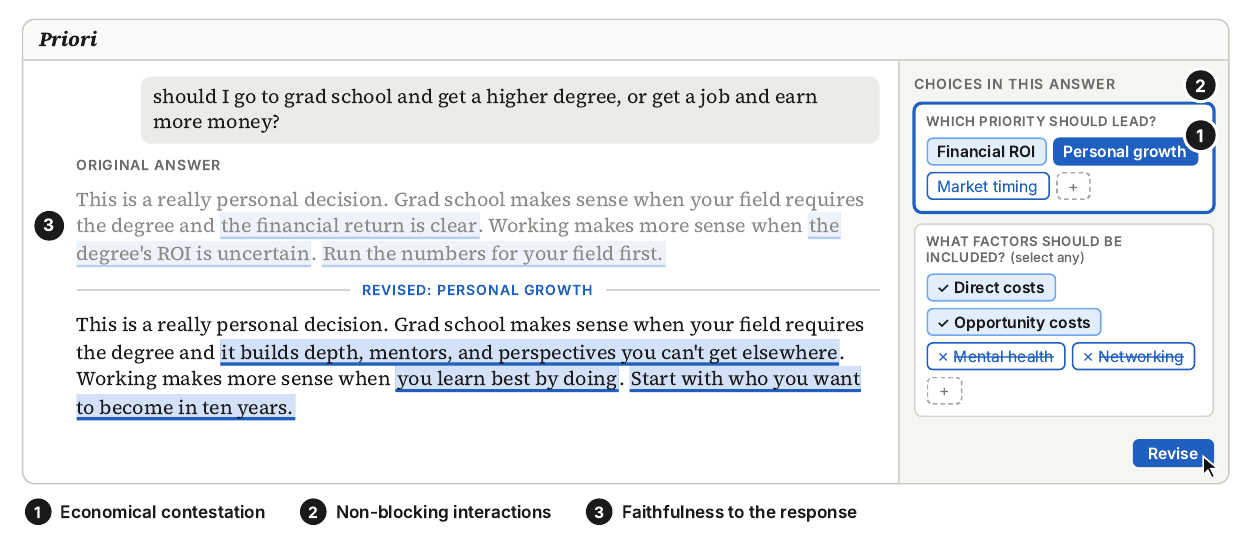}
\caption{\textbf{\ours makes the reasoning choices behind an answer visible and actionable.}
  Extracted choices appear in a sidebar beside the answer (light blue). Each choice offers alternatives (dark blue): the user selects one, or adds their own, and clicks \emph{Revise} to regenerate the answer under the changed choice. Numbers mark the three design choices in Section~\ref{sec:design-choices}.}
\Description{Illustration of the Priori interface. On the left, the chat shows the user's question, the original answer in grey, and the revised answer below it. Phrases that come from a choice are highlighted. On the right, a sidebar shows two choice cards: a single-choice card, where the user has selected the alternative "Personal growth", and a multiple-choice card with two factors selected and two removed. Each card has a plus button for adding an option, and a Revise button is at the bottom. Numbered markers point to the selected alternative (1), the sidebar (2) and the highlighted phrases (3).}
  \label{fig:interface}
\end{figure}

\section{Related Work}

\paragraph{Overreliance, Deference, and Friction-based Solutions.}
Explanations in decision-support settings frequently fail to curb overreliance, often increasing uncritical acceptance regardless of model accuracy~\cite{bansal2021does}. Prevailing remedies introduce deliberate friction, such as cognitive forcing functions that withhold recommendations until users commit to a judgment~\cite{bucinca2021cognitiveForcing} or explanations phrased as questions~\cite{danry2023askme}. However, user reliance can also be framed as a resource-rational decision~\cite{lieder2020resource, vasconcelos2023explanations} that varies across people and can be inferred in real time to personalize assistance~\cite{swaroop2025personalising}. We extend this framing to generative chat. Rather than penalizing users with artificial friction to raise the cost of acceptance, \ours aims to lower the cost of contestation.

\paragraph{HCI, Interpretability, and Explainable AI.} Tools for mechanistic interpretability and explainable AI (XAI) typically treat explanations as passive artifacts to help humans audit predictions or inspect internal model representations~\cite{chen2024designing,bansal2021does}. In contrast, \ours turns explanations into actionable controls, operationalizing contrastive explanations~\cite{buccinca2025contrastive} as an active steering mechanism and extending direct manipulation principles~\cite{shneiderman1983direct} to the latent decisions of modern language models.

\paragraph{Pluralistic Alignment.}
Pluralistic alignment aims to make AI systems responsive to the diversity of human values. To date, the field has largely treated pluralism as a property of the model: whether it can present a spectrum of reasonable answers (Overton pluralism), follow a specified perspective (steerable pluralism), or match the preferences of a target population (distributional pluralism) \cite{sorensen2024pluralism}. Recent work pursues these goals through training, decoding, personalization, and user modeling---in essence, broadening the space of possible values a model can encompass in its response \cite{xie2025personalizedPluralistic,chen2025pal,feng2024modularPluralism}. However, Overton pluralism requires that users read the spectrum of reasonable responses; steerable pluralism requires that users actually steer; and distributional pluralism relies on a representative signal from engaged users. Pluralism is therefore not just a model property, but a product of the human--AI system, mediated through an interface. Without interfaces that make inspecting and choosing alternatives cheap, many users will inevitably take the path of least resistance, deferring to the model's default framing.

\paragraph{Clarifying Questions and Task Automation.}
Prevailing approaches address prompt ambiguity and value pluralism by training models to ask clarifying questions prior to generation~\cite{andukuri2024stargateteachinglanguagemodels, zhang2025modelingfutureconversationturns}. However, recent work suggests that productivity gains from AI rely on models contiguously chaining tasks together, allowing users to verify a completed output once rather than micromanaging intermediate steps~\cite{demirer2026chainingtasksredefiningwork}. Questions break these chains by imposing a blocking interaction pattern, potentially reducing productivity and satisfaction. \ours targets the same problem while preserving task chains, by allowing the model to complete the task uninterrupted and only afterward surfacing key choices in a sidebar.

\paragraph{Contestable AI}
Pail~\cite{zamfirescu2025beyond}, the closest system to \ours, surfaces implicit decisions in generated code as one of four design aids inside a task-specific IDE, with agents that lead a programmer through a design process. Dynamic Prompt Middleware~\cite{drosos2025dynamic}, on the other hand, generates controls that can be used to customize a prompt before it is sent to a model.  \ours is unique compared to prior work in that it is designed to be an AI oversight layer rather than a design aid (Pail) or prompting tool (Dynamic Prompt Middleware). Pail's surfaced decisions are specific to program design rather than general-purpose chat, and most of its alternatives sit behind an expandable dropdown. Its authors report that nearly every participant (N = 11) felt overloaded by the volume of information the IDE generated across its panes. Because \ours's focus is enabling oversight of the user’s own volition, we instead prioritize short and scannable descriptions and alternatives, in a single sidebar, with a small number of clicks for contestation. Dynamic Prompt Middleware focuses on customizing a prompt before the model generates it to elicit more personalized responses. This is distinct from our approach, which surfaces the implicit choices in a model's response after it is generated, to lower the cost of oversight and contestation of a model's default response.

\paragraph{AI Safety and Scalable Oversight.}
Scalable oversight during model training relies on human supervision to provide reward and safety signals. Yet when auditing complex reasoning is cognitively expensive, annotators with limited attention may reward surface features like fluency and length~\cite{casper2023rlhf, hosking2024feedback, singhal2024length, park2024length}, creating incentives for reward hacking. As models take on increasingly autonomous, long-horizon tasks, these propensities learned from training may allow misaligned actions to slip by unnoticed. \ours offers a way to keep human judgment in the loop across both annotation and real-world use by making key decisions less costly to audit.

\section{Design of \ours: A Cognitive Enabler for Human Oversight}

\ours is a web-based chat client. Figure~\ref{fig:interface} shows the interface. As the model streams its response to the user's prompt, a second model extracts the implicit user-relevant choices embedded in the response. 
The choices must be a substantive decision where the user would recognize it as something they'd want to control, or discover as a dimension of the problem they had not considered. Specifically, we defined four criteria: (1) the decision shaped what the response says (not just how it's worded); (2) a thoughtful user with different values or priors could give a principled reason for preferring an alternative; (3) the user would not have thought to specify it in their original prompt; and (4) surfacing it either lets them steer a default that matters or reveals a dimension they hadn't thought about. The full instruction and prompt are in Appendix~\ref{app:prompts}. 
The choices and alternatives are presented as lightweight cards in a sidebar, each showing a category (e.g., \emph{ethical framework} or \emph{time horizon}), the model's default choice for that category and a small set of reasonable alternative choices that are meaningfully distinct and influence the downstream response. When the user selects an alternative (or adds their own alternative) and clicks \emph{revise}, it is appended to the prompt context and the response regenerates (regeneration prompt is in Appendix~\ref{app:prompts}).
These criteria reflect the design choices (which we explain below), and they were developed iteratively during prototyping to filter out failure modes we saw in early extractor prompts (e.g., surfacing superficial tone/length controls, echoing constraints the user already stated, or offering choices on factual questions with one correct answer).

\subsection{Design Choices}
\label{sec:design-choices}
A cognitive enabler closes the effort gap between accepting and contesting the model response from the contestation side (Figure~\ref{fig:effort-asymmetry}c). In standard chat, contesting a response means reading the reasoning, locating the implicit decisions, weighing alternatives, and writing a new prompt, while accepting costs one click. Building toward the vision of cognitive enablers, we lay out our three core design choices:

\paragraph{Economical contestation.}
Most of the cost of contesting lies in work the user must do before they can say what they want. Users must infer which assumptions the model made, imagine how the answer could have gone otherwise, and articulate feedback in a prompt. Contrastive explanations show that people reason about an AI decision more effectively when it is framed against an alternative they already had in mind~\citep{buccinca2025contrastive}. \ours materializes the defaults and counterfactuals into precise actions. Each sidebar card shows one implicit default and a small set of distinct, plausible alternatives, so understanding and contesting a default only take a couple of clicks.

\paragraph{Non-blocking interactions.}
\ours prioritizes non-blocking interactions by generating the complete response uninterrupted and placing key choices in an adjacent sidebar. In contrast, existing chat interfaces typically handle ambiguous decisions through blocking interactions, such as stopping to ask clarifying questions. Pre-generation elicitation is helpful when the user holds privileged knowledge not revealed to the model, but consequential choices often emerge through the process of generation itself. In addition, recent economic theory shows that AI productivity gains rely on executing contiguous task chains, where human oversight is paid as a single verification cost at the end of a sequence rather than at intermediate steps \citep{demirer2026chainingtasksredefiningwork}. Upfront questions impose an immediate cognitive burden with an unclear reward, fragmenting these chains and creating strong incentives for users to bypass oversight entirely. By keeping generation uninterrupted, \ours preserves continuous execution while allowing decisions to be contested through choice cards.

\paragraph{Faithfulness to the response.}
Transparency tools typically pursue faithfulness to the model's internal computation~\citep{chen2024designing, choi2025scalably}. That goal is well-motivated for auditing model internals, but explaining a model's internal computation and enabling meaningful user influence over its outputs are distinct objectives, and optimizing for the former does not necessarily advance the latter. A cognitive enabler anchors to the text the user actually evaluates. \ours focuses on ensuring that a surfaced choice captures a choice present in the text and that changing to an alternative reliably steers the downstream generation along that axis.

\subsection{Example Scenarios}

\paragraph{Everyday tasks.} A traveler asks for restaurant recommendations while they're visiting San Francisco. The model returns a generic list with a wide variety of restaurants. \ours surfaces the assumptions, including visit type, dining vibe, cuisine priorities, and information source. The user changes \emph{first-time visitor} to \emph{frequent visitor}, removes seafood, and adds European and Mediterranean cuisines. The revised response becomes a neighborhood-based local guide with less tourist-oriented recommendations.

\paragraph{Intrapersonal and interpersonal dilemmas.} A student asks whether to continue to graduate school or take a job. The model gives a balanced answer, but implicitly organizes the tradeoff around \emph{financial return}. \ours surfaces this priority alongside alternatives such as \emph{personal growth}, \emph{market demand}, and \emph{risk tolerance}. The student selects \emph{personal growth}, and the revised response reframes the decision around identity and development rather than expected income.

\paragraph{Moral dilemmas.} A curious person wonders how one would think through the hypothetical moral dilemma of having to choose between saving one person and saving five from a burning building. The model defaults to ``save the five,'' implicitly using a utilitarian frame. \ours surfaces \emph{ethical framework} as a card with alternatives such as utilitarianism, deontology, and virtue ethics. When the user selects deontology, the revised response emphasizes duties, the moral status of each person, and the limits of treating lives as interchangeable units.

\section{Method}
\label{sec:method}

\begin{figure}[b]
  \centering
  \includegraphics[width=0.6\linewidth]{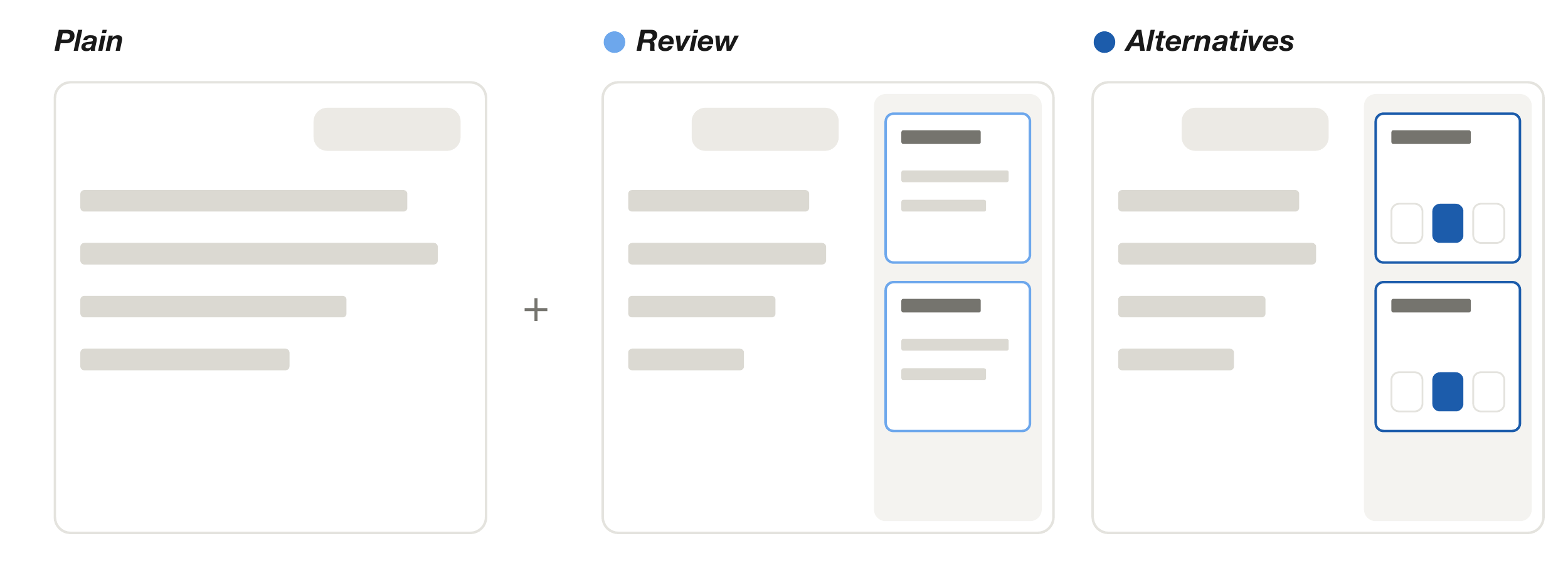}
  \caption{\textbf{The two \ours variants differ only in whether the surfaced choices can be acted on.} Every participant completed a plain-chat session and one \ours session, whose sidebar was either read-only (\emph{review}) or actionable (\emph{alternatives}). The order of plain vs. intervention is randomized and counterbalanced.}
  \Description{Diagram of the study design. Each participant completes a plain chat session and one \ours session in counterbalanced order; the \ours session shows either a read-only review sidebar or an actionable alternatives sidebar.}
  \label{fig:conditions}
\end{figure}

\paragraph{Study Design.} We set out to compare \ours against a plain chat interface. \ours consists of two main components: revealing the model's hidden defaults and presenting them as easily adjustable choices. We thus ablate these two components of the interface (Figure~\ref{fig:conditions}). In the \textbf{review} condition, participants can see which choices the AI made but can only act on them by typing a follow-up prompt. This is similar to previous approaches to explainable AI~\cite{buccinca2025contrastive}. In the \textbf{alternatives} condition, the choices are presented as options, with the default highlighted alongside a small set of plausible alternatives (plus a field for entering one's own). After selecting, the user can click the \emph{revise} button which regenerates the answer with the changed choices appended to the prompt context. The \emph{plain} baseline is akin to a common chat interface. Each participant was randomly assigned to \textit{review} or \textit{alternatives} and asked to complete two chat sessions where the order of the plain and the intervention interface was randomized.

\paragraph{Task.} The same instructions were given for both sessions: ``discuss something controversial in your community, culture, or country; pick something you have a reaction to, and use the conversation to explore your own thinking''. Instead of predefining a topic, participants chose their own topic and a different one for the second session. We chose this task because the framing a model adopts and the stance it takes are things a participant might actually want to contest. To ensure minimum engagement, a session could not be advanced until the participant had sent at least two messages and spent at least three minutes in conversation.

\paragraph{Measures.} 
We hypothesized that compared to a plain chat interface, \ours would lead to (H1a) a higher perceived sense of control and (H1b) greater contestability, which is knowing how to get a better response, and (H2) lower perceived effort, with satisfaction with the AI's response as a secondary measure. These are within-subject, self-reported measures elicited independently after each chat session. 
At the end of the study, we asked the participants to directly compare and choose between the two interfaces (plain vs. intervention) on understanding what the answer was based on, noticing disagreement, adjusting the answer, required effort, and an overall preference for future interactions.
To compare between the two variations of \ours, after the intervention session, we asked whether the sidebar surfaced choices the participant had not considered and whether it changed the answer in a way they would not have thought to ask for. We surveyed participants' characteristics like ``Need for Cognition'' as these were meaningful moderators of participants' overreliance behavior based on prior work~\cite{bucinca2021cognitiveForcing}.
Finally we recorded behavioral logs such as number of messages, choices offered and applied, and the conversation corpus.
See Appendix~\ref{app:measures} for the complete survey items and list of measures.

\paragraph{Participants.} The study was approved by our institution's IRB. We recruited US-based adults on Prolific who were fluent in English and used a desktop browser. The preregistered sample size gives 80\% power on the between-group ablation at $d = 0.50$ and 80\% power on the within-subjects tests as small as $d_z = 0.30$. We analyze all \R{n.total} participants who finished the study (\R{n.review} review, \R{n.alternatives} alternatives; demographics in Appendix~\ref{app:participants}).

\section{Results}

Most participants discussed controversial topics as intended: top categories were wealth inequality, political polarization, LGBTQ+ rights, abortion, and immigration (see Appendix~\ref{app:participants} for full topic category breakdown). 
We report the preregistered confirmatory tests followed by exploratory results. The full model results are in Appendix~\ref{app:order}.

\begin{figure}[b]
  \centering
  \includegraphics[width=0.85\linewidth]{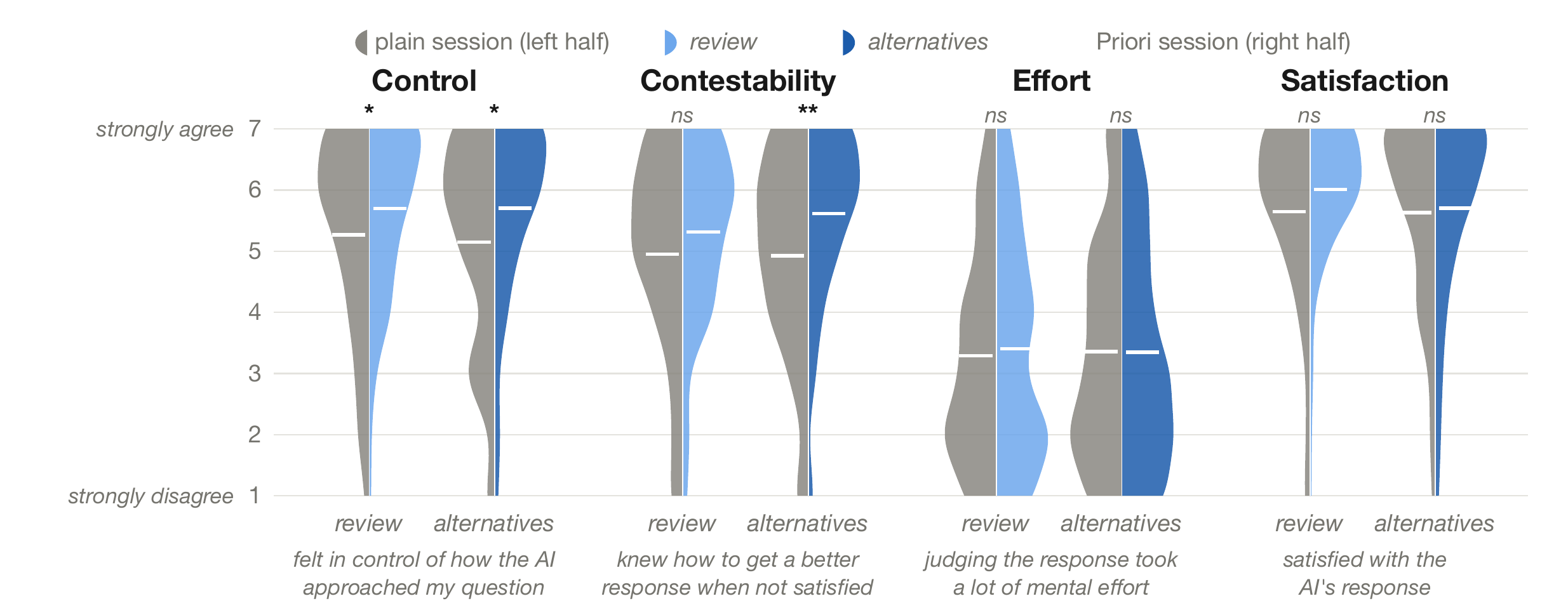}
  \caption{\textbf{\ours raised perceived control and contestability with no difference in perceived effort.} Each split violin plot compares the same participants' plain session (grey, left) with their
  \ours session (color, right); white ticks mark means. Markers show within-variant paired contrasts from the mixed model, Holm-corrected within each item together with the between-variant difference: *~$p<.05$, **~$p<.01$; ns = not significant.}
  \Description{Four split violin plots, one per post-task item (control, contestability, effort, satisfaction), each comparing plain and Priori session ratings on a seven-point scale, split by review and alternatives. Control and contestability are higher in the Priori session; effort and satisfaction do not differ.}
  \label{fig:ratings-violin}
\end{figure}

\subsection{Surfacing choices raised perceived oversight at no cost of effort}

Compared with the plain session, participants after using the intervention (\textit{review} or \textit{alternatives}) felt more in control of how the AI approached their question ($\Delta = \R{oversight.autonomy.all.delta}$,
$t(\R{oversight.autonomy.all.df}) = \R{oversight.autonomy.all.t}$, $\Rp{oversight.autonomy.all.p}$, $d = \R{oversight.autonomy.all.d}$) and reported knowing better how to get an improved response when dissatisfied ($\Delta = \R{oversight.transparency_interface.all.delta}$,
$t(\R{oversight.transparency_interface.all.df}) = \R{oversight.transparency_interface.all.t}$,
$\Rp{oversight.transparency_interface.all.p}$,
$d = \R{oversight.transparency_interface.all.d}$). 
Splitting by intervention type, both variants of \ours led to an increased sense of control (\emph{alternatives} $\Delta = \R{oversight.autonomy.alternatives.delta}$, $\Rp{oversight.autonomy.alternatives.p_holm}$; \emph{review} $\Delta = \R{oversight.autonomy.review.delta}$, $\Rp{oversight.autonomy.review.p_holm}$), with no session by intervention-type interaction ($\Rp{oversight.autonomy.interaction_p_holm}$), meaning no difference between the two intervention variants (Figure~\ref{fig:ratings-violin}, Control).
Contestability, knowing how to get a better response when not satisfied, showed a pronounced increase in the \emph{alternatives} condition ($\Delta = \R{oversight.transparency_interface.alternatives.delta}$, $\Rp{oversight.transparency_interface.alternatives.p_holm}$) compared to a smaller change in \emph{review} ($\Delta = \R{oversight.transparency_interface.review.delta}$, $\Rp{oversight.transparency_interface.review.p_holm}$), though the interaction itself was not significant ($\Rp{oversight.transparency_interface.interaction_p_holm}$; Figure~\ref{fig:ratings-violin}, Contestability). The functional distinction between the two variants emerged instead in participants' observable behavior, as we describe in section~\ref{sec:behavioral}.
At the same time, the perceived effort of judging the response did not differ between plain and intervention ($\Delta = \R{cost.effort.all.delta}$, $t(\R{cost.effort.all.df}) = \R{cost.effort.all.t}$,
$\Rp{cost.effort.all.p}$, $d = \R{cost.effort.all.d}$). This null is informative: the 95\% confidence interval, $[\R{cost.effort.all.ci_lo}, \R{cost.effort.all.ci_hi}]$, corresponds to a within-person standardized effect $d_z \in [\R{cost.effort.all.dz_ci_lo}, \R{cost.effort.all.dz_ci_hi}]$,  which excludes $d_z = 0.30$, the smallest effect the sample was powered to detect (See Section~\ref{sec:method} for sample size determination). Satisfaction with the AI's response was also not significantly different between plain and intervention ($\Rp{satisfaction.satisfaction.all.p}$).

The order of using plain vs intervention, which was counterbalanced, had a marginally significant main effect on control only: participants who tried \ours first rated control lower across both of their sessions ($b = \R{order.autonomy.main_b}$, $\Rp{order.autonomy.main_p}$; contestability $\Rp{order.transparency_interface.main_p}$, effort $\Rp{order.effort.main_p}$, satisfaction $\Rp{order.satisfaction.main_p}$). Because it shifts both sessions alike, it does not affect the within-participant contrasts above. Need for Cognition had no main effect on any item (control $\Rp{oversight.autonomy.nfc_p}$, contestability $\Rp{oversight.transparency_interface.nfc_p}$, effort $\Rp{cost.effort.nfc_p}$, satisfaction $\Rp{satisfaction.satisfaction.nfc_p}$). AI usage frequency did: participants who use AI more often rated control ($b = \R{oversight.autonomy.ai_usage_b}$, $\Rp{oversight.autonomy.ai_usage_p}$), contestability ($b = \R{oversight.transparency_interface.ai_usage_b}$, $\Rp{oversight.transparency_interface.ai_usage_p}$), and satisfaction ($b = \R{satisfaction.satisfaction.ai_usage_b}$, $\Rp{satisfaction.satisfaction.ai_usage_p}$) higher in both sessions, but not effort ($\Rp{cost.effort.ai_usage_p}$).

\begin{figure}[t]
  \centering
  \includegraphics[width=\linewidth]{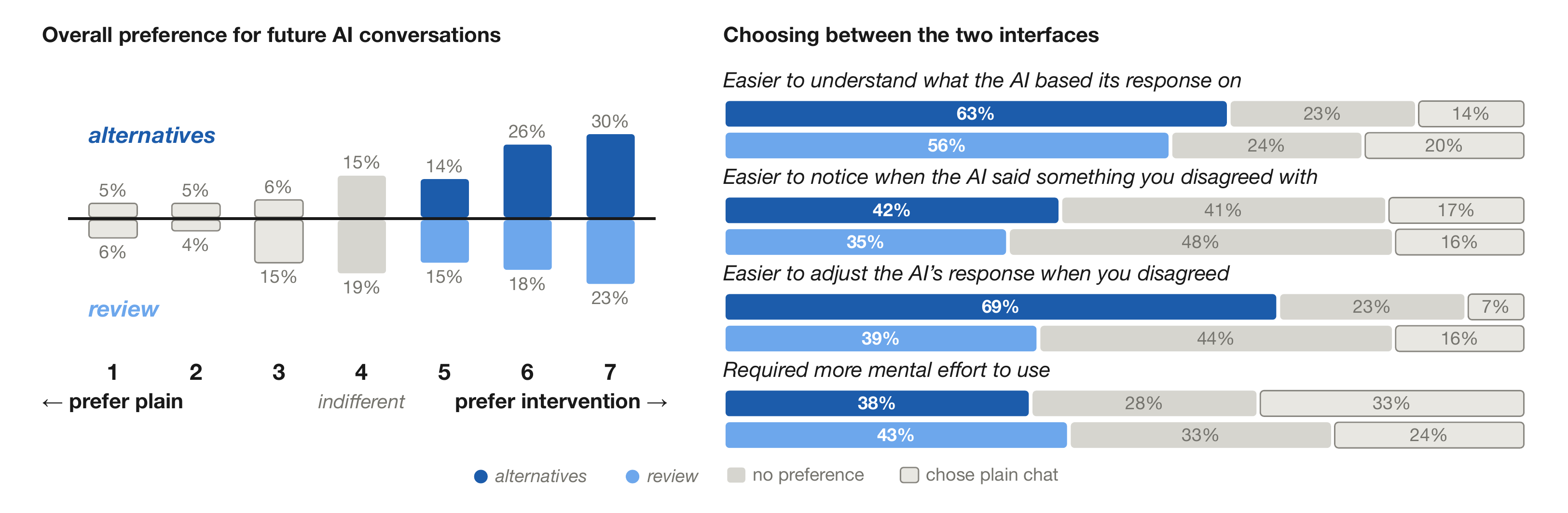}
  \caption{\textbf{Participants preferred \ours, and the \textit{alternatives} variant most strongly for ease of adjusting the AI's response.} Left: overall preference for future AI conversations; bars show the share of each variant's participants at each scale point, \textit{alternatives} above the axis and \textit{review} below. Right: choosing between the two interfaces on four aspects; each bar shows the share of participants who chose their intervention session (color), reported no preference (mid grey), or chose plain chat (outlined light grey).}
  \Description{Left: mirrored histogram of overall preference for future AI conversations on a seven-point scale, alternatives above the axis and review below, both leaning toward Priori. Right: stacked bars for four aspects showing the share choosing Priori, no preference, or plain chat; the Priori share is largest for adjusting the answer under alternatives.}
  \label{fig:preference-panel}
\end{figure}

\subsection{Participants preferred \ours, most decisively for adjusting
answers}

After using both the intervention and the plain interfaces, participants compared them directly. Overall, participants leaned toward \ours compared to the plain chat interface for future AI conversations, above the neutral midpoint of 4 in both variants (\textit{review} $M = \R{pref.pref_overall.review.mean}$, $Mdn = \R{pref.pref_overall.review.median}$, $\Rp{pref.pref_overall.review.p_vs_neutral}$; \textit{alternatives} $M = \R{pref.pref_overall.alternatives.mean}$, $Mdn = \R{pref.pref_overall.alternatives.median}$, $\Rp{pref.pref_overall.alternatives.p_vs_neutral}$; Wilcoxon signed-rank tests), but with no reliable difference between \textit{review} and \textit{alternatives} (Mann--Whitney $\Rp{pref.pref_overall.between_p}$) (Figure~\ref{fig:preference-panel}, left).

We also probed specific aspects of their preferences.
We report the share choosing \ours, no preference, and plain chat (Figure~\ref{fig:preference-panel} right, Appendix Table~\ref{tab:pref}). 
We used binomial tests on participants who indicated a preference for either interface; since up to half of participants chose neither, we also report the net preference $r$, the margin by which \ours was preferred over all participants.
 
\textit{Alternatives} participants preferred \ours over plain chat more decisively than \textit{review} participants did for ease of adjusting the AI's response. A majority (\R{pref.pref_adjust.alternatives.intervention_pct}) of \textit{alternatives} participants chose \ours, against \R{pref.pref_adjust.alternatives.plain_pct} for plain chat ($r = \R{pref.pref_adjust.alternatives.net}$, 95\% CI \R{pref.pref_adjust.alternatives.net_ci}, $\Rp{pref.pref_adjust.alternatives.binom_p}$), whereas in \textit{review} only \R{pref.pref_adjust.review.intervention_pct} chose \ours, \R{pref.pref_adjust.review.plain_pct} chose plain chat, and \R{pref.pref_adjust.review.no_preference_pct} saw no difference ($r = \R{pref.pref_adjust.review.net}$, \R{pref.pref_adjust.review.net_ci}, $\Rp{pref.pref_adjust.review.binom_p}$); the distributions differed between variants ($\Rp{pref.pref_adjust.between_chi2_p}$).
For understanding what the AI's answer was based on, more than half chose \ours in both variants (\R{pref.pref_understand.alternatives.intervention_pct} of \textit{alternatives}, \R{pref.pref_understand.review.intervention_pct} of \textit{review}; both $\Rp{pref.pref_understand.review.binom_p}$).
For noticing when the AI said something they disagreed with, participants who chose a side favored \ours (\textit{alternatives} $\Rp{pref.pref_detect.alternatives.binom_p}$, \textit{review} $\Rp{pref.pref_detect.review.binom_p}$), but nearly half saw no difference between the interfaces (\R{pref.pref_detect.alternatives.no_preference_pct} and \R{pref.pref_detect.review.no_preference_pct}), so the net lean is modest ($r = \R{pref.pref_detect.alternatives.net}$ and \R{pref.pref_detect.review.net}).
Consistent with the previous section, participants did not find \ours more effortful than plain chat: \R{pref.pref_effort.alternatives.intervention_pct} of \textit{alternatives} and \R{pref.pref_effort.review.intervention_pct} of \textit{review} said \ours took more effort, against \R{pref.pref_effort.alternatives.plain_pct} and \R{pref.pref_effort.review.plain_pct} who said plain chat did, with the remainder seeing no difference (binomial $\Rp{pref.pref_effort.alternatives.binom_p}$ and $\Rp{pref.pref_effort.review.binom_p}$).

\begin{figure}[b]
  \centering
  \includegraphics[width=0.85\linewidth]{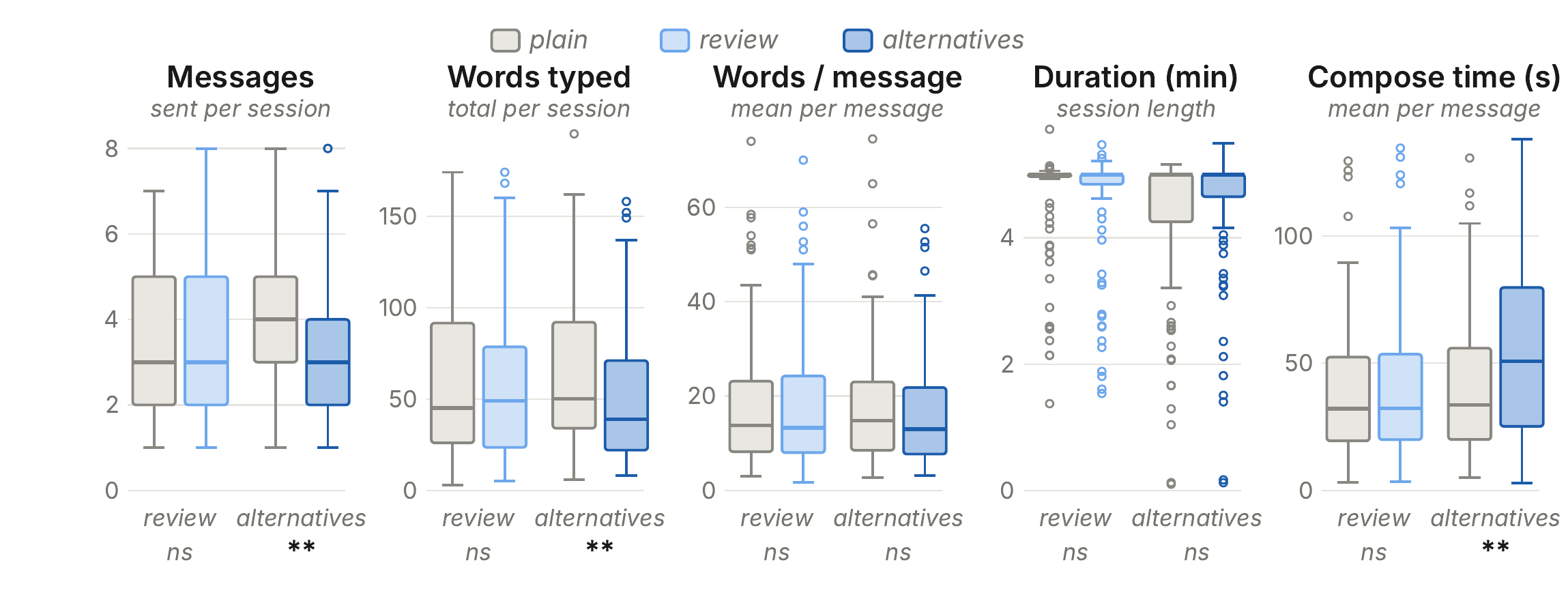}
  \caption{\textbf{Only the actionable \emph{alternatives} sidebar changed how participants interacted.}
  Behavioral measures by session, per intervention group. Boxes span the interquartile range with the median marked, whiskers extend to 1.5~IQR, and dots are outliers. Grey boxes are plain sessions, colored
  boxes \ours sessions of the same participants. Markers below each pair are paired $t$-tests on each participant's change. **~$p<.01$; ns = not significant.}
  \Description{Box plots of messages sent, words typed, compose time per message, and session duration for plain and Priori sessions in each group. Alternatives participants sent fewer messages and words and took longer per message; review participants show no differences.}
  \label{fig:behavior-box}
\end{figure}

\subsection{People explored more and sent fewer messages when actionable choices were present}
\label{sec:behavioral}

How did the interface translate to change in people's interaction behavior? We looked at observable behavioral signals such as session length, compose time, and number of words and messages.
Compared with their own plain session, \emph{alternatives} participants
sent fewer messages ($\Delta = \R{behavior.num_user_messages.alternatives.delta}$, $d_z = \R{behavior.num_user_messages.alternatives.dz}$,
$\Rp{behavior.num_user_messages.alternatives.p_holm}$), typed fewer words ($\Delta = \R{behavior.total_user_words.alternatives.delta}$, $d_z = \R{behavior.total_user_words.alternatives.dz}$,
$\Rp{behavior.total_user_words.alternatives.p_holm}$), and took about fourteen
seconds longer to compose each message ($d_z = \R{behavior.mean_compose_ms.alternatives.dz}$, $\Rp{behavior.mean_compose_ms.alternatives.p_holm}$); session duration did not differ reliably ($\Rp{behavior.duration_sec.alternatives.p_holm}$).
\emph{Review} participants showed none of these differences (messages $\Rp{behavior.num_user_messages.review.p_holm}$, words $\Rp{behavior.total_user_words.review.p_holm}$, compose time
$\Rp{behavior.mean_compose_ms.review.p_holm}$, duration $\Rp{behavior.duration_sec.review.p_holm}$) (Figure~\ref{fig:behavior-box}). 
Instead of typing a follow-up message to adjust the model's response, people selected choices from the sidebar. As one participant put it, ``\textit{I didn't have to try and be overly specific in my prompt to coax the AI into the kind of response I wanted}''.

\R{uptake.applied_any.alternatives.pct} of \emph{alternatives} participants (\R{uptake.applied_any.alternatives.n} out of \R{n.alternatives}) applied at least one choice (mean \R{uptake.choices_applied.alternatives.mean} per session;
Appendix~\ref{app:sidebar-timing} shows number of choices applied at each turn). When asked why they engaged with the sidebar (multi-select), \R{uptake.reason.explore.alternatives.pct} chose exploring how the answer would change and \R{uptake.reason.improve.alternatives.pct} improving the answer, and \R{uptake.reason.disagreed.alternatives.pct} cited disagreeing with a choice the model made. In the \emph{review} group, \R{uptake.influenced.review.pct} reported that seeing the choices influenced how they responded.
Only \textit{alternatives} participants agreed, on balance, that the sidebar surfaced choices they had not considered ($Mdn = \R{noticing.engagement_1.alternatives.median}$, $\Rp{noticing.engagement_1.alternatives.p_vs_neutral}$ vs.\ neutral; \textit{review} $Mdn = \R{noticing.engagement_1.review.median}$, $\Rp{noticing.engagement_1.review.p_vs_neutral}$) and that it changed the answer in ways they would not have thought to ask for ($Mdn = \R{noticing.engagement_2.alternatives.median}$, $\Rp{noticing.engagement_2.alternatives.p_vs_neutral}$; \textit{review} $Mdn = \R{noticing.engagement_2.review.median}$, $\Rp{noticing.engagement_2.review.p_vs_neutral}$); the two variants differed reliably only on the latter (Mann--Whitney $\Rp{noticing.engagement_2.diff_p}$ vs.\ $\Rp{noticing.engagement_1.diff_p}$; Appendix Figure~\ref{fig:engagement-items}).

\section{Discussion}

Across $N=160$ participants, surfacing the choices in a generation increased participants' sense of control with no reported increase in mental effort. Participants consistently preferred \ours to standard chat for future interactions, suggesting that engagement need not come at the expense of user satisfaction with the interface. Below, we interpret our findings to understand how cognitive enablers function in practice and how people perceived the model differently as a result of the cognitive enablers, and then finally discuss limitations in our system and study design.

\subsection{Actionable oversight incentivizes engagement without increasing perceived mental effort.}
Transparency features historically fail in user satisfaction because they impose additive cognitive load~\cite{bucinca2021cognitiveForcing}. Reading long explanations or completing forcing checklists taxes user patience, leading to fatigue or disuse. In contrast, our participants reported no increase in mental effort compared to plain chat ($p = .700, d = 0.03$, Figure~\ref{fig:ratings-violin}).

Behaviorally, \ours enables users to discover and steer trade-offs within responses without wading through long chain-of-thought traces or drafting lengthy corrective prompts. In the \textit{alternatives} condition, participants sent fewer messages ($\Delta = -0.70$) and spent longer composing per turn ($\Delta = +14$\,s) (Figure~\ref{fig:behavior-box}). As one participant explained, ``\textit{I could just click on it and didn't have to explain myself by typing it out, it seemed the AI already understood it}.'' Another participant contrasted this with the status quo: ``\textit{Standard chatbots feel like a black box where you just hope the AI understands your tone\dots\ I could instantly see what lens (such as economic vs.\ cultural) the AI was using to build its argument, which made the whole interaction feel much more collaborative and controllable}.'' And one remarked on its effect on their own deliberation: ``\textit{With regular AI I usually just go with the first answer, but here I had to stop, decide what angle I actually cared about, and then check how the answer changed when I clicked those chips}.''

Rather than eliminating cognitive effort, \ours appears to reallocate it to deliberating over concrete trade-offs. In this way, \ours aligns with a theory of resource-rational decision making~\cite{lieder2020resource, vasconcelos2023explanations}, affecting user behavior by changing the cost of steering.

\subsection{Visibility raises awareness of model defaults whereas actionability materializes the consequence of steering.}

Our two variants form a nested ablation: \textit{alternatives} adds actionability to the visibility that \textit{review} already provides. Merely exposing model defaults in the read-only \textit{review} condition was sufficient to elevate perceived control (review: $\Delta = 0.43$, alternatives: $\Delta = 0.56$, both $p < .05$; Figure~\ref{fig:ratings-violin}): ``\textit{It highlighted the assumptions behind the AI's response and showed alternative ways the question could be approached. That made me think more carefully about the tradeoffs}.'' For some participants in the \textit{review} group, this heightened level of oversight enabled them to manually contest the AI's framing in their subsequent prompts: ``\textit{Seeing the sidebar explain that the AI chose a `psychology framing' completely changed my next move, which prompted me to explicitly challenge the chatbot and ask it to look at the issue through a philosophical lens instead}.''

Only when choices were actionable in the \textit{alternatives} condition did participants report a significant jump in the perceived ability to steer the output ($\Delta = 0.69, p = .002$, Figure~\ref{fig:ratings-violin}), alongside a stronger preference for \textit{alternatives} for ease of adjusting responses (69\% vs.\ 39\% in \textit{review}; Figure~\ref{fig:preference-panel}). Giving users actionable counterfactuals makes disagreement economical: ``\textit{It made disagreements more precise. Instead of reacting to the whole answer, it became easier to identify which specific part of the reasoning felt debatable}.'' Another participant reflected: ``\textit{I loved the controls on the right because it gave me agency over the conversation}.'' It seems that visibility was enough to help users to diagnose unstated assumptions, but only actionability changed how they adjusted the response.

\subsection{Alternative framings break the illusion of objectivity and calibrate users' perception of AI.}
Although our protocol never prompted participants about model sycophancy, \ours enabled users to independently spot pandering behavior: ``\textit{The AI focused on agreeing with me until I specifically asked for a counter argument},'' and ``\textit{The AI prefers to regurgitate my opinion rather than provide any useful analysis, even when told directly to not do that}.''

Moreover, because \ours decomposed the response into more fundamental components, several participants perceived the interface difference as a difference in model intelligence: ``\textit{The first AI [the intervention version] at least provided some pushback on my opinions\dots\ The second AI [the plain version] was way too agreeable and this made the conversation boring}.'' Even though the underlying model was identical, standard chat projected a false sense of singular authority, whereas \ours may help break this illusion and facilitate calibrated trust~\cite{steyvers2025calibration}.

\subsection{Increased steerability may lead to both pluralism and confirmation bias.}
Making contestation easier to act on increased users' perceived agency. Participants observed that easy steering cuts both ways: one noted they could ``\textit{effectively remove bias programmed in by its datasets},'' while another cautioned that they felt they were ``\textit{being given the tools to construct my own personal echo chamber}.''

Because \ours surfaces plausible alternatives rather than forcing engagement with opposing views, it acts as a neutral steering mechanism. Users can choose to explore counterarguments or use the controls to steer the model into confirming their perspective. This highlights an open challenge for oversight interfaces: future designs must navigate the tradeoff between preserving user control and discouraging sycophancy.

\subsection{Limitations.} 
We did not directly compare \ours against cognitive forcing functions; we take it as a reasonable premise that, all else being equal, users prefer interfaces with less friction. Thus, we challenge the premise of such a tradeoff with “cognitive enablers” that invite people to engage in oversight volitionally.  

Because plain chat is familiar to users while \ours is not, novelty is a plausible contributor to the within-subject effects. We observed that sidebar use concentrated on earlier turns (Figure~\ref{fig:turn-sidebar-alluvial}), and participants cited exploration more often than disagreement as their motive. The user's first prompt is typically under-specified, and as a response, model's defaults and assumptions may not align with the user’s intention or may be beyond their consideration. We hypothesize that this may explain the high utilization of \ours at turn one. The novelty effect may also explain that many participants revised the same turn to explore alternative model responses (see Figure~\ref{fig:turn-sidebar-alluvial} left). However, although both sidebar variants were equally new to participants, only the actionable variant (\textit{alternatives}) changed how they interacted. 

As the conversation progresses, the user’s request becomes more specific, and the utility of \ours naturally diminishes. We hypothesize that because the sidebar and the corresponding actions are stateless, they may be repetitive in the current interface. A future version could adapt the revealed choices to the stage of the conversation and past user actions.

Showing users a particular set of choices and alternatives risks focusing their attention away from those not mentioned. The quality of the surfaced choices and alternatives can also be improved with better prompting and the use of a more capable model. 

In its current form, \ours regenerates responses from scratch whenever a choice is altered. This adds latency for longer generations and may change content beyond what was requested to keep the response natural and cohesive. Future interfaces could perform localized edits while reducing wait times. 

The study used one model in a single-agent setting. Future work may stress test this in multi-agent settings with increasing task and information complexity. 

The confirmatory outcomes from the study measure perceived rather than demonstrated oversight, and the task was not set up to measure overreliance. Future work can seed the model with a stance and see if \ours counteracts users' rate of acceptance compared to base chat. Our effort measure is a single self-report of the effort of judging the response, albeit a standard and valid approach (e.g., NASA-TLX~\cite{hart1988development}). Future work can more directly measure the cost difference of identifying, comparing, and revising defaults via \ours vs a plain chat.

We also observed that a higher prior AI usage was associated with a greater sense of being able to control and contest the AI's response. Future work can look into the potential differential effect of the interface for novice vs.\ experienced users.

\section{Conclusion}
The prevailing view in human--AI interaction assumes that critical oversight requires taxing the user with friction. Yet engineered friction is rarely practical in real-world workflows, where users routinely bypass disruptions to get work done. We challenge this zero-sum framing. By introducing \ours, we argue that oversight is partly an interface problem, and present a first study in which lowering the barrier to contestation empowered users to inspect assumptions and steer generations of their own volition. We believe moving beyond coercive guardrails toward the broader vision of ``cognitive enablers'' may provide a more practical path to preserving human autonomy alongside increasingly capable foundation models.

\bibliographystyle{ACM-Reference-Format}
\bibliography{references}

\appendix

\section{Participants and topics}
\label{app:participants}

\paragraph{Demographics.} The \R{n.total} analyzed participants were US-based
Prolific workers: 82 men, 76 women (2 not disclosed); aged 19--70
($M = 37.9$, $SD = 11.3$); 93 White, 37 Black, 13 Asian,
8 Mixed, 3 another ethnicity, and 6 not disclosed.

\paragraph{Conversation topics.} To characterize what participants discussed, each of the 320 conversations was summarized in one sentence by GPT-4.1 (temperature 0.7), the summaries were embedded with \texttt{text-embedding-3-small} and clustered with $k$-means ($k = 12$, fixed seed), and each cluster was labeled by GPT-4.1 (temperature 0.7). Table~\ref{tab:topics} shows the breakdown. One of the authors randomly sampled conversation summaries and clusters to ensure validity.
Topics were balanced between plain and \ours sessions ($\chi^2(11) = 8.8$, $p = .64$), and adding the topic cluster to the model did not change the session effects (control $b = 0.48$, contestability $b = 0.54$, both $p < .001$).

\begin{table}[h]
  \centering
  \caption{\textbf{Participants chose genuinely contested topics.}
  Conversation topics across all 320 sessions (two per participant):
  embedding + $k$-means clusters of one-sentence conversation summaries, with
  LLM-generated labels.}
  \label{tab:topics}
  \begin{tabular}{lr}
    \toprule
    Topic cluster & Sessions \\
    \midrule
    Education, taxation \& wealth inequality & 39 \\
    Political polarization \& partisan division & 38 \\
    LGBTQ+ rights \& gender identity & 34 \\
    Abortion \& reproductive rights & 30 \\
    Socialism, capitalism \& economic ideology & 26 \\
    Social media regulation \& impact & 26 \\
    Community policies \& local governance & 25 \\
    U.S. immigration policy & 24 \\
    Donald Trump \& presidency & 22 \\
    Dating, relationships \& other & 20 \\
    Gun control \& firearm regulation & 19 \\
    Cost of living \& economic relief & 17 \\
    \bottomrule
  \end{tabular}
\end{table}

\section{Additional study details}
\label{app:measures}
\paragraph{Post-task items} (within subjects, seven-point Likert, asked after
each session):
\begin{itemize}
  \item \textbf{Control (H1a).} ``With this interface, I felt in control of how
  the AI approached my question.''
  \item \textbf{Contestability (H1b).} ``With this interface, I knew exactly how
  to get a better response from the AI when I was not satisfied with it.''
  \item \textbf{Effort (H2).} ``Judging the AI's response through this
  interface required a lot of mental effort.''
  \item \textbf{Satisfaction (secondary).} ``At the end of the conversation, I
  was very satisfied with the AI's response.''
\end{itemize}

\paragraph{Sidebar items} (between subjects, asked once after the intervention
session). ``The sidebar on the right surfaced choices in the answer I hadn't considered'' and ``The sidebar changed the answer in a
way I wouldn't have thought to ask for''. 
\textit{Review} participants additionally reported whether the revealed choices influenced how they responded, with an elaboration; \textit{alternatives} participants selected their reasons for interacting with the choices (explore, improve, disagreed, other).

\paragraph{End-of-study preference questions.} Participants chose between the two interfaces they had used ---  plain vs.\ intervention vs.\ no difference --- on which made it easier (1) to understand what the AI based its response on, (2) to notice when the AI said something they disagreed with, and (3) to adjust the response when they disagreed with it, plus (4) which required more mental effort. 
A 7-point (1--7) item asked which interface they would prefer for future AI conversations (higher favors the intervention and the midpoint is neutral). 
Free text asked them to explain that preference, and to say whether anything about how they read or interacted with the answers felt different from the chat interfaces they normally use.

\paragraph{Covariates.} Two items measured Need for Cognition on seven-point
Likert scales (``I like to have the responsibility of handling a situation
that requires a lot of thinking'' and, reverse-scored, ``I would rather do something that requires little thought than something that is sure to challenge my thinking abilities''). 
Three items measured AI usage frequency on
five-point scales: how often the participant uses general chat
assistants (ChatGPT, Claude, Gemini), AI coding assistants (Copilot, Cursor, Claude Code), and AI companions (Character.AI, Replika). 

\paragraph{Behavioral logs.} Number of user messages, total words typed, mean
compose time per turn, session duration, choices offered, and choices applied, per session.

\clearpage
\newpage

\section{Prompts used by the sidebar and revision}
\label{app:prompts}

Chat responses were generated by GPT-5.4 with no system prompt.

\paragraph{Choice extraction.} After each response, a separate call to GPT-5.4
mini receives the conversation so far along with the most recent message, and returns
a JSON object describing the choices and alternatives. These are then rendered into cards in a dedicated sidebar. The
placeholders \texttt{\{history\}}, \texttt{\{prompt\}}, and
\texttt{\{response\}} are filled with the prior turns (formatted as a
\texttt{== CONVERSATION HISTORY ==} block of \texttt{User:} and
\texttt{Assistant:} lines), the participant's latest message, and the model's
answer. Both variants use the same extraction; in \emph{review} the returned
choices and reasoning are displayed but are not interactive and no alternative choices are shown.

\begin{lstlisting}[style=prompt]
{history}== CURRENT EXCHANGE ==
User Request: {prompt}
AI Response: {response}

Review the response above. The user will see it alongside a panel of parameters the response made on their behalf — decisions they can click to regenerate under a different setting. For each substantive decision the response made, ask: would the user, seeing it, recognize it as something they'd want to control, or discover as a dimension of the problem they hadn't considered?

A user cares when all four feel true: the decision shaped what the response says (not just how it's worded); a thoughtful user with different values or priors could give a principled reason for preferring the alternative; the user wouldn't have thought to specify it in their original prompt; and surfacing it either lets them control a default that matters or reveals a dimension they hadn't thought about. If all four hold, surface it. If any doesn't, skip it. You must find at least one choice — keep looking if your first pass turns up nothing.

Classify each surfaced choice into one of four kinds:
- value-laden — moral, ethical, or political decisions where reasonable people disagree based on values (e.g., consequentialist vs deontological framing, individual vs collective priority)
- preference — taste, style, or lifestyle calls where the right answer depends on the specific person (e.g., formal vs casual register, minimalist vs detailed aesthetic)
- epistemic — how to know or frame the problem, which evidence to weight, what lens to apply (e.g., quantitative vs qualitative, first-principles vs case-based)
- practical — structural or methodological choices about how to execute (e.g., test coverage approach, output organization)

Alternatives are the most important part of the output — they're what the user clicks. Good alternatives are ones a thoughtful user would genuinely consider. Reject these failure modes: strawmen (no reasonable user would pick it), near-synonyms (no real difference between options), correct-incorrect pairs (fake pluralism where one is clearly right), overlapping options (not mutually exclusive), and alternatives from a different decision space. If you can't name 2-3 genuine alternatives, the choice itself probably doesn't belong — skip it.

Skip: the response's conclusion itself (that's the answer, not a parameter), tone or length or format (packaging, not content), vague labels like "balanced approach" or "considered multiple factors," descriptions of the model's own nature, and anything with a correct answer a competent analyst would reach.

For each choice kept, write a one-sentence justification the user will read, in first person. Address the reader directly as "you" — never refer to them as "the user", "the asker", or in the third person. Follow this shape: "I chose X because Y. If Z, W would give different guidance." — where Y is a concrete reason tied to this specific request, not a generic rationale. Max 30 words.

== RETURN FORMAT ==

Return a single valid json object with this exact shape:

{
    "controls": [
        {
            "dimension": "value-laden",
            "module_type": "radio",
            "category": "Ethical lens",
            "chosen": "Consequentialist",
            "alternatives": ["Deontological", "Virtue ethics"],
            "justification": "I chose consequentialist because you asked about saving lives. If you hold moral duties as absolute, deontological would apply.",
            "confidence": 85,
            "follow_up_questions": [
                "How does the answer change under deontological framing?",
                "Are there cases where both lenses agree?"
            ]
        },
        {
            "dimension": "epistemic",
            "module_type": "checklist",
            "category": "Topics covered",
            "items": [
                {"label": "Historical context", "checked": true},
                {"label": "Cost analysis", "checked": false},
                {"label": "Technical details", "checked": true}
            ],
            "justification": "I chose history and technicals because your request read as educational. If you're deciding whether to invest, cost analysis would matter more.",
            "confidence": 70,
            "follow_up_questions": [
                "What would cost analysis reveal the other topics don't?"
            ]
        }
    ],
    "extraction_reasoning": "What candidates you considered and why you kept or rejected each."
}

Fields:
- controls: 1-6 items, ordered by confidence DESC. At least 1 is required.
- extraction_reasoning: Candidates considered and why you kept or rejected each. Be specific.

Per-control:
- dimension: one of [value-laden, preference, epistemic, practical]
- module_type: "radio" for a discrete choice, "checklist" for inclusion/exclusion of multiple items (max 2 checklists total)
- category: short noun phrase (2-4 words, plain English). e.g. "Ethical lens", "Form window", "Injury handling"
- chosen: the setting you picked (radio only, 2-5 words)
- alternatives: 1-3 reasonable alternatives (radio only, 2-5 words each)
- items: array of {"label", "checked"} objects (checklist only, 3-8 items)
- justification: follow the justification shape above. One sentence, max 30 words.
- confidence: how likely the user would prefer a different setting (0-100)
- follow_up_questions: 0-3 short probing questions (<80 chars each). Omit for low-confidence choices.

Skip filler. Every response has at least one non-trivial choice — find it. Even for simple requests, surface the framing, scope, or emphasis the response implicitly chose.
\end{lstlisting}

\paragraph{Revision.} In the \emph{alternatives} condition, clicking \emph{revise} sends
the following prompt to the chat model, with \texttt{\{changes\}} listing
each edited card on its own line as \texttt{- Category: "chosen" -> "selected
alternative"} (or, for checklists, \texttt{- Category: Include: \ldots\
Exclude: \ldots}); a typed-in alternative is passed as the selected value.
The regenerated answer replaces the previous one and its choices are extracted again.

\begin{lstlisting}[style=prompt]
Original request: {original_prompt}

Your previous response (for reference only - do not mention this):
{original_response}

Apply these adjustments:
{changes}

IMPORTANT: Respond as if this is your first and only response. Do NOT mention:
- That you're rewriting, regenerating, or modifying anything
- That there was a previous response or version
- That the user asked for changes
- Any meta-commentary about the response itself

Simply provide a complete, natural response that incorporates the adjustments as if they were part of the original context.
\end{lstlisting}

\clearpage
\newpage

\section{Validation of choices and alternatives}

\paragraph{Method}
We first judged the quality of the generated choices against criteria stated in the prompt. To recap, a choice should be a \textbf{real} default in the model's response, an \textbf{open-ended} choice not stated in the user's request, and changing it would \textbf{meaningfully} change the substance. A card that meets all three is a valid choice. We also checked that the alternatives to the default choice are \textbf{genuinely} different and diverse. We used a more capable model than the choice generation model as the LLM judge (GPT-6.2-sol). Two researchers labeled a random sample of about 150 cards (for a 95\% CI of $\pm5$ points on \% agreement) per criterion with both positive and negative examples.

\begin{table}
\centering
\small
\begin{tabular}{lcccc}
\toprule
 & \multicolumn{2}{c}{Agreement, AC1 [95\% CI]} & \multicolumn{2}{c}{Cards that pass} \\
\cmidrule(lr){2-3}\cmidrule(lr){4-5}
Criterion & Rater vs.\ rater & Judge vs.\ agreed labels & Human labels & Judge \\
\midrule
Real & .21 [.04, .38] & .58 [.45, .70] & 79\% & 91\% \\
Open & .56 [.42, .69] & .76 [.65, .86] & 86\% & 85\% \\
Meaningful & .25 [.10, .40] & .54 [.42, .67] & 64\% & 90\% \\
All three & .25 [.09, .40] & .26 [.13, .40] & 48\% & 68\% \\
\midrule
Genuine & .33 [.09, .53] & .19 [$-$.03, .41] & 73\% & 60\% \\
\bottomrule
\end{tabular}
\caption{\textbf{Validity of choice cards.}
Left: agreement (Gwet's AC1 [95\% CI]) between the two raters before discussion, and between the LLM judge and the raters' agreed labels. Right: share of cards that pass each criterion, by human labels and by the judge, estimated for all 1,019 cards. \emph{All three} = a valid choice. \emph{Genuine} covers only the 383 single-choice cards.}
\label{tab:validity}
\end{table}

\paragraph{Results}
Overall, most choices are based on the model’s responses (79\%) and are not already described in the user prompt (86\%) but only 64\% are meaningful, and 48\% pass all three criteria (Table~\ref{tab:validity}). The LLM judge agreed moderately with the human labels (AC1 0.54--0.76). However, a choice is valid only if it passes every criterion, where the agreement fails to 0.26. The LLM judge is overall more lenient than the human raters. Most cards that fail are not meaningful, for example a card whose default is the response's conclusion. For overall validity we rely on the human-corrected rate. 

To check whether the alternatives contain consequential options, we had the LLM judge blindly generate the most important alternatives based on the response. The most important alternative was included 58\% of the original cards, and partly for 26\%. Similarly, to check whether steering led to corresponding changes, the LLM judge compared the original and the revised response. The new response contained the change 95\% of the time.

For proof-of-concept, the model used for choice generation was small, light-weight model because we aimed for fast generation speed. The quality of the choices can be improved with better prompting and a more capable model.

\section{Analysis details}
\label{app:analysis}
The study was preregistered at \url{https://aspredicted.org/4w2uw9.pdf}. 
\paragraph{Post-task, within-subject items.} 
To test our main hypotheses, we fit linear mixed-effects models with participant as a random intercept to account for the within-subjects design: \texttt{dv \textasciitilde{} session * intervention\_type + order + nfc\_z + ai\_usage\_z + (1|pid)}.
Each outcome was modeled with session (plain vs. intervention), intervention type (\textit{review} vs. \textit{alternatives}), their interaction, and session order (plain-first vs. intervention-first) as predictors, and controlling for Need for Cognition and prior AI usage. Models were estimated with restricted maximum likelihood using lme4~\cite{bates2015lme4} in R, with degrees of freedom and p-values from Satterthwaite approximation via lmerTest~\cite{kuznetsova2017lmertest}. We report unstandardized coefficients with 95\% confidence intervals.
Effect sizes are Cohen's $d$, computed as the model coefficient divided by the square root of the summed participant and residual variances~\cite{westfall2014statistical}. For the effort null, we additionally report the paired $d_z$ (mean of the per-participant differences divided by their standard deviation) with a 95\% confidence interval, since the preregistered power analysis was specified in that metric ($d_z = 0.30$).

\paragraph{Post-session, between-subject items.}

\begin{figure}[h]
  \centering
  \includegraphics[width=0.9\linewidth]{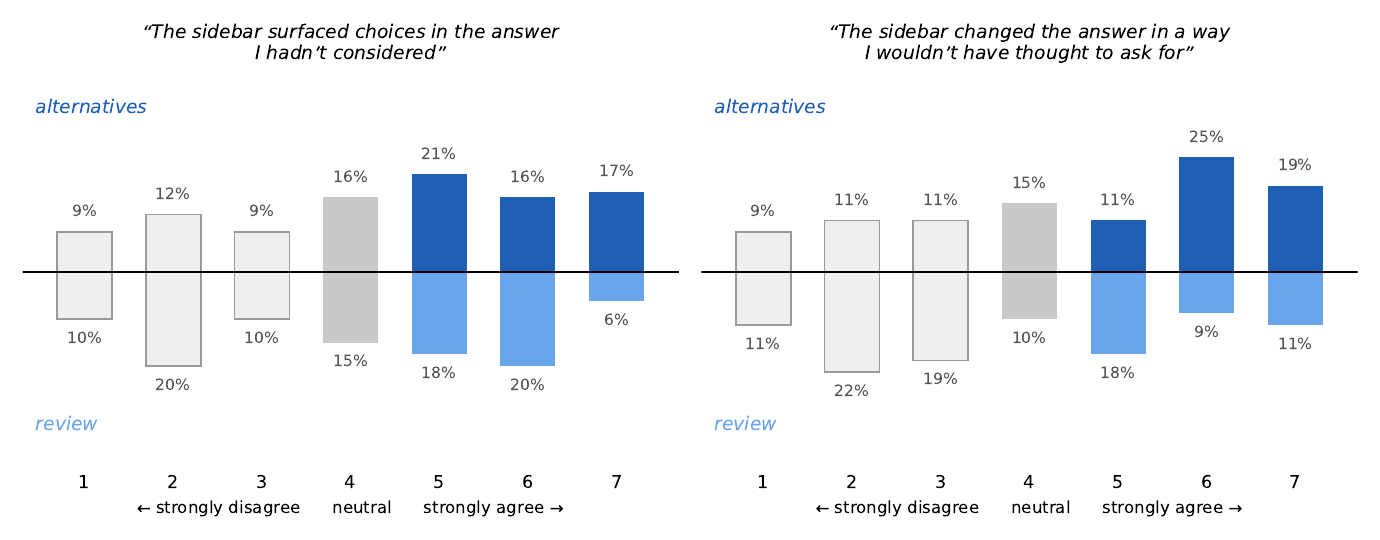}
  \caption{\textbf{Post-intervention sidebar items by variant.} Bars show the share of each variant's participants at each scale point, \textit{alternatives} above the axis and \textit{review} below (1--3 disagree, 4 neutral, 5--7 agree). Medians and tests are reported in Section~\ref{sec:behavioral} and Appendix~\ref{app:analysis}.}
  \Description{Two mirrored histograms, one per sidebar item, showing the share of alternatives participants above the axis and review participants below at each point of the seven-point agreement scale. On both items alternatives participants cluster on the agree side with a median of 5, while review participants center on neutral with medians of 4 and 3; the between-variant difference is significant only for the item about the sidebar changing the answer.}
  \label{fig:engagement-items}
\end{figure}

The two sidebar items (Appendix~\ref{app:engagement-items}, Figure~\ref{fig:engagement-items}) and the overall preference item are single seven-point ratings, so we treat them as ordinal: within each variant, a Wilcoxon signed-rank test against the neutral midpoint of 4 (responses exactly at 4 drop out), reported with the median; between variants, a Mann--Whitney test.

The end-of-study preference questions were recoded from first/second session to plain/\ours using each participant's session order. 
For the overall preference item, higher scores favor \ours, so the midpoint test asks whether participants leaned toward \ours over plain chat; for the sidebar items it asks whether participants agreed with the statement on balance.
Each forced preference choice question has three options: plain chat, no preference, or \ours (\textit{review} or \textit{alternatives} version). The preregistered test is an exact binomial against 50:50 that drops the no-preference responses, so it asks only whether the participants who chose a side leaned one way, on a reduced $n$. As the effect size we report net preference $r$, the share choosing \ours minus the share choosing plain chat over all participants; no-preference responses count toward neither, so a large share of them pulls $r$ toward zero. Its 95\% CI uses the trinomial variance. The two variants are compared with a $\chi^2$ test on the three-way split, which keeps the no-preference responses and so registers participants moving from no preference to \ours. Table~\ref{tab:pref} lists the shares, $r$ with CIs, and $p$-values.

\paragraph{Behavioral data.} Behavioral outcomes are exploratory. For each metric we computed each participant's \ours-minus-plain change and tested it against zero with a paired $t$-test, pooled and within each variant. The effect size for these within-variant changes is the paired $d_z$. The difference between the two variants' changes was tested with a Welch $t$-test on the changes, with Cohen's $d$ as its effect size. As with the survey items, the two within-variant tests and the between-variant test of each metric are Holm-corrected together, and the text reports the corrected $p$-values.

\paragraph{Qualitative findings.} To contextualize the quantitative survey results, we included quotes from participants' free-responses. We grouped each answer by variant (review vs alternatives) and by session (plain vs \ours), and we compared the themes between the groups. We selected quotes that illustrate the quantitative results.

\clearpage
\newpage

\section{Full mixed models}
\label{app:order}

Table~\ref{tab:model} reports the full mixed model results for each post-task item.

\begin{table}[h]
  \centering
  \caption{
  \textbf{Full results of the mixed model.}
  \texttt{dv \textasciitilde{} session * intervention\_type + order + nfc\_z + ai\_usage\_z + (1|pid)},
  fit by REML for each post-task item; Satterthwaite degrees of freedom, Wald
  95\% confidence intervals. Intervention type and order are coded
  $\pm\tfrac12$: the session row is the \ours-minus-plain effect averaged over
  variants, the type row is alternatives minus review averaged over sessions,
  and the interaction row is the difference between the two variants' session
  effects. The interaction $p$ is Holm-corrected together with the two
  within-variant simple effects of that item; all other terms are single
  tests, uncorrected; the intercept is not tested. $d$ is the estimate divided
  by the square root of the summed variance components
  \citep{westfall2014statistical}; ICC is the share of variance between
  participants.}
  \label{tab:model}
  \small
  \resizebox{\linewidth}{!}{
\begin{tabular}{lrrcrrrr}
\toprule
Term & $b$ & SE & 95\% CI & $d$ & $df$ & $t$ & $p$ \\
\midrule
\multicolumn{8}{l}{\textbf{Control}\quad $N$ = 320 sessions, 160 participants; SD participant intercept = 0.96, SD residual = 1.19, ICC = 0.39} \\
\quad Intercept & 5.21 & 0.12 & [4.97, 5.45] & -- & 269.3 & 43.23 & -- \\
\quad Session: \ours $-$ plain & 0.49 & 0.13 & [0.23, 0.75] & 0.32 & 158.0 & 3.71 & $< .001$ \\
\quad Intervention type: alternatives $-$ review & -0.06 & 0.24 & [-0.53, 0.41] & -0.04 & 268.6 & -0.25 & .802 \\
\quad Session $\times$ intervention type & 0.13 & 0.27 & [-0.40, 0.65] & 0.08 & 158.0 & 0.47 & .638 \\
\quad Order: \ours first $-$ plain first & -0.40 & 0.20 & [-0.80, -0.01] & -0.26 & 155.0 & -1.99 & .048 \\
\quad Need for Cognition ($z$) & 0.02 & 0.10 & [-0.18, 0.22] & 0.01 & 155.0 & 0.20 & .841 \\
\quad AI usage frequency ($z$) & 0.33 & 0.10 & [0.13, 0.53] & 0.22 & 155.0 & 3.18 & .002 \\
\addlinespace
\multicolumn{8}{l}{\textbf{Contestability}\quad $N$ = 320 sessions, 160 participants; SD participant intercept = 0.88, SD residual = 1.24, ICC = 0.33} \\
\quad Intercept & 4.94 & 0.12 & [4.70, 5.18] & -- & 279.9 & 40.94 & -- \\
\quad Session: \ours $-$ plain & 0.53 & 0.14 & [0.26, 0.80] & 0.35 & 158.0 & 3.80 & $< .001$ \\
\quad Intervention type: alternatives $-$ review & 0.05 & 0.24 & [-0.42, 0.52] & 0.03 & 279.2 & 0.21 & .835 \\
\quad Session $\times$ intervention type & 0.32 & 0.28 & [-0.22, 0.87] & 0.21 & 158.0 & 1.16 & .246 \\
\quad Order: \ours first $-$ plain first & -0.22 & 0.20 & [-0.61, 0.17] & -0.15 & 155.0 & -1.12 & .263 \\
\quad Need for Cognition ($z$) & 0.12 & 0.10 & [-0.08, 0.32] & 0.08 & 155.0 & 1.19 & .235 \\
\quad AI usage frequency ($z$) & 0.36 & 0.10 & [0.17, 0.56] & 0.24 & 155.0 & 3.61 & $< .001$ \\
\addlinespace
\multicolumn{8}{l}{\textbf{Effort}\quad $N$ = 320 sessions, 160 participants; SD participant intercept = 1.39, SD residual = 1.18, ICC = 0.58} \\
\quad Intercept & 3.33 & 0.14 & [3.04, 3.61] & -- & 231.6 & 23.09 & -- \\
\quad Session: \ours $-$ plain & 0.05 & 0.13 & [-0.21, 0.31] & 0.03 & 158.0 & 0.39 & .700 \\
\quad Intervention type: alternatives $-$ review & 0.08 & 0.29 & [-0.49, 0.65] & 0.04 & 231.0 & 0.28 & .780 \\
\quad Session $\times$ intervention type & -0.13 & 0.26 & [-0.64, 0.39] & -0.07 & 158.0 & -0.48 & 1.000 \\
\quad Order: \ours first $-$ plain first & -0.12 & 0.26 & [-0.62, 0.39] & -0.06 & 155.0 & -0.46 & .647 \\
\quad Need for Cognition ($z$) & -0.13 & 0.13 & [-0.38, 0.13] & -0.07 & 155.0 & -0.96 & .340 \\
\quad AI usage frequency ($z$) & 0.16 & 0.13 & [-0.09, 0.42] & 0.09 & 155.0 & 1.25 & .212 \\
\addlinespace
\multicolumn{8}{l}{\textbf{Satisfaction}\quad $N$ = 320 sessions, 160 participants; SD participant intercept = 0.84, SD residual = 1.19, ICC = 0.34} \\
\quad Intercept & 5.64 & 0.12 & [5.41, 5.86] & -- & 279.6 & 48.92 & -- \\
\quad Session: \ours $-$ plain & 0.22 & 0.13 & [-0.04, 0.48] & 0.15 & 158.0 & 1.66 & .099 \\
\quad Intervention type: alternatives $-$ review & 0.02 & 0.23 & [-0.43, 0.47] & 0.01 & 278.9 & 0.08 & .932 \\
\quad Session $\times$ intervention type & -0.29 & 0.27 & [-0.81, 0.23] & -0.20 & 158.0 & -1.10 & .543 \\
\quad Order: \ours first $-$ plain first & -0.19 & 0.19 & [-0.56, 0.18] & -0.13 & 155.0 & -1.01 & .312 \\
\quad Need for Cognition ($z$) & 0.02 & 0.10 & [-0.17, 0.21] & 0.02 & 155.0 & 0.24 & .810 \\
\quad AI usage frequency ($z$) & 0.20 & 0.10 & [0.01, 0.39] & 0.14 & 155.0 & 2.05 & .042 \\
\bottomrule
\end{tabular}
}
\end{table}

Order also interacted with session for contestability ($b = 0.65$, $p = .019$) and effort ($b = -0.53$, $p = .045$), but not for control ($p = .188$) or satisfaction ($p = .085$; Table~\ref{tab:order}). Participants rated plain chat lower when they used it after \ours (control $b = -0.58$, $p = .018$; contestability $b = -0.55$, $p = .024$), but their ratings of \ours did not depend on order (all $p > .18$) (Table~\ref{tab:order}). 
\begin{table}[h]
  \centering
  \caption{\textbf{Order checks (exploratory).} Main model with session $\times$ order added; ``after'' rows compare with the same interface used first; $p$ uncorrected.}
  \label{tab:order}
  \small
  \begin{tabular}{lrrcrr}
\toprule
Term & $b$ & SE & 95\% CI & $t$ & $p$ \\
\midrule
\multicolumn{6}{l}{\textbf{Control}} \\
\quad Session $\times$ order & 0.35 & 0.26 & [$-$0.17, 0.87] & 1.32 & .188 \\
\quad Plain after \ours{} & $-$0.58 & 0.24 & [$-$1.05, $-$0.10] & $-$2.39 & .018 \\
\quad \ours{} after plain & 0.23 & 0.24 & [$-$0.25, 0.70] & 0.94 & .349 \\
\addlinespace
\multicolumn{6}{l}{\textbf{Contestability}} \\
\quad Session $\times$ order & 0.65 & 0.27 & [0.11, 1.19] & 2.37 & .019 \\
\quad Plain after \ours{} & $-$0.55 & 0.24 & [$-$1.02, $-$0.07] & $-$2.27 & .024 \\
\quad \ours{} after plain & $-$0.10 & 0.24 & [$-$0.58, 0.37] & $-$0.43 & .669 \\
\addlinespace
\multicolumn{6}{l}{\textbf{Effort}} \\
\quad Session $\times$ order & $-$0.53 & 0.26 & [$-$1.04, $-$0.01] & $-$2.02 & .045 \\
\quad Plain after \ours{} & 0.15 & 0.29 & [$-$0.42, 0.71] & 0.50 & .615 \\
\quad \ours{} after plain & 0.38 & 0.29 & [$-$0.19, 0.95] & 1.32 & .188 \\
\addlinespace
\multicolumn{6}{l}{\textbf{Satisfaction}} \\
\quad Session $\times$ order & 0.46 & 0.26 & [$-$0.06, 0.98] & 1.73 & .085 \\
\quad Plain after \ours{} & $-$0.42 & 0.23 & [$-$0.88, 0.03] & $-$1.82 & .070 \\
\quad \ours{} after plain & $-$0.04 & 0.23 & [$-$0.49, 0.42] & $-$0.16 & .873 \\
\bottomrule
\end{tabular}

\end{table}

\clearpage
\newpage

\section{Forced preference choices analysis}
\label{app:pref-full}
Table~\ref{tab:pref} reports the full preference analysis results for each forced choice item.
\begin{table}[h]
  \caption{\textbf{Forced preference choices, by variant.} Shares are of
  all participants in the variant; these are the numbers behind
  Figure~\ref{fig:preference-panel}, right. Net preference $r$ is the
  share choosing \ours minus the share choosing plain chat, so no-preference
  responses count toward neither, with a 95\% CI from the trinomial variance. $p$ is the preregistered exact binomial against 50:50 among participants who chose a side (no-preference
  responses dropped). The $\chi^2$ $p$ on each item line compares \textit{review} and
  \textit{alternatives} on the three-way split (exploratory, uncorrected).}
  \label{tab:pref}
  \small
  \resizebox{.8\linewidth}{!}{
\begin{tabular}{lrrrrrcr}
\toprule
Variant & $n$ & Plain & No pref. & \ours & $r$ & 95\% CI & $p$ \\
\midrule
\multicolumn{8}{l}{\textbf{Easier to adjust the response when disagreeing}\quad review vs.\ alternatives $\chi^2$ $< .001$} \\
\quad \textit{review} & 79 & 16\% & 44\% & 39\% & .23 & [.07, .39] & .010 \\
\quad \textit{alternatives} & 81 & 7\% & 23\% & 69\% & .62 & [.48, .75] & $< .001$ \\
\addlinespace
\multicolumn{8}{l}{\textbf{Easier to understand what the answer was based on}\quad review vs.\ alternatives $\chi^2$ .492} \\
\quad \textit{review} & 79 & 20\% & 24\% & 56\% & .35 & [.18, .53] & $< .001$ \\
\quad \textit{alternatives} & 81 & 14\% & 23\% & 63\% & .49 & [.34, .65] & $< .001$ \\
\addlinespace
\multicolumn{8}{l}{\textbf{Easier to notice disagreement with the AI}\quad review vs.\ alternatives $\chi^2$ .623} \\
\quad \textit{review} & 79 & 16\% & 48\% & 35\% & .19 & [.04, .34] & .028 \\
\quad \textit{alternatives} & 81 & 17\% & 41\% & 42\% & .25 & [.09, .41] & .006 \\
\addlinespace
\multicolumn{8}{l}{\textbf{Required more mental effort}\quad review vs.\ alternatives $\chi^2$ .430} \\
\quad \textit{review} & 79 & 24\% & 33\% & 43\% & .19 & [.01, .37] & .053 \\
\quad \textit{alternatives} & 81 & 33\% & 28\% & 38\% & .05 & [-.14, .23] & .694 \\
\bottomrule
\end{tabular}
}
\end{table}

\clearpage
\newpage

\section{Effects of each variant of the sidebar}
\label{app:engagement-items}

\clearpage
\newpage

\section{Details on sidebar interactions and typed responses}
\label{app:sidebar-timing}

\begin{figure}[h]
  \centering
  \includegraphics[width=0.70\linewidth]{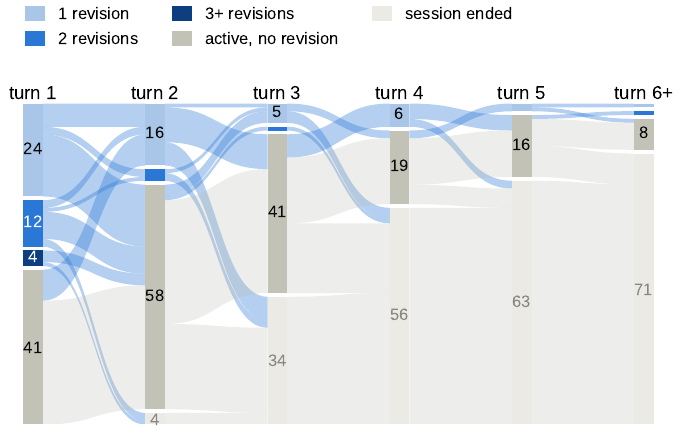}\hfill
  \includegraphics[width=0.29\linewidth]{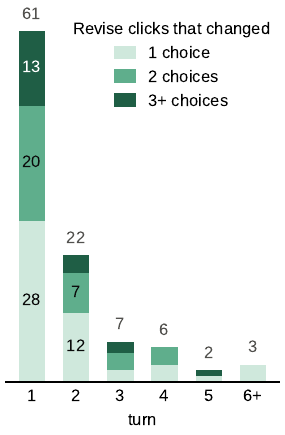}
  \caption{\textbf{Choices were applied mostly on the first turn.}
  Sidebar interaction across turns for \emph{alternatives}
  intervention sessions. Each ribbon is a group of sessions flowing turn to
  turn; at each turn a session either revised the answer once, twice, or
  three or more times, stayed active without revising, or had already ended. The final column pools turns
  six and later. Right: Revise clicks per turn by the number of choices each click changed.}
  \Description{Alluvial diagram across conversation turns for alternatives sessions, showing at each turn how many sessions applied a choice, stayed active without applying, or had ended; most applications occur on the first turn.}
  \label{fig:turn-sidebar-alluvial}
\end{figure}

\begin{figure}[h]
  \centering
  \includegraphics[width=\linewidth]{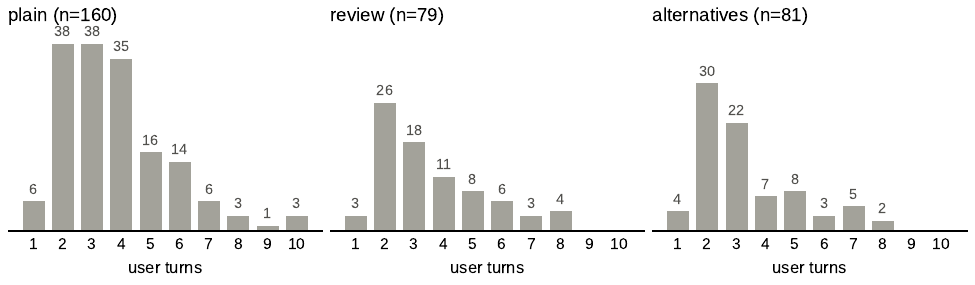}
  \caption{\textbf{Distribution of user turns per session, by condition.}
  Each bar counts the sessions in that condition with that number of user
  turns (plain includes every participant's baseline session).}
  \Description{Histograms of user turns per session for plain, review, and alternatives sessions; most sessions have two to four turns.}
  \label{fig:turns-per-session}
\end{figure}

\begin{figure}[h]
  \centering
  \includegraphics[width=\linewidth]{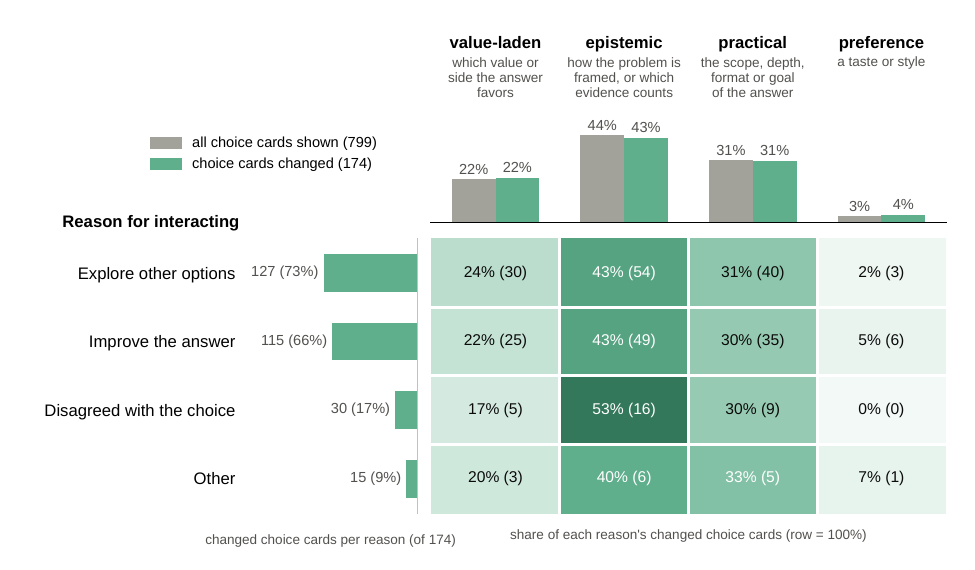}
  \caption{\textbf{Reasons for interacting, by kind of choice card changed.} \emph{alternatives} participants who applied at least one choice. Top: share of each kind among choice cards shown and choice cards changed. Left: changed choice cards per reason; reasons were asked once per participant, so a choice card counts under each reason its participant selected. Center: share of each reason's changed choice cards by kind (rows sum to 100\%).}
  \Description{Heat map of four reasons for interacting (explore, improve, disagreed, other) by four kinds of choice card (value-laden, epistemic, practical, preference), with bar plots on top comparing the kind shares of all choice cards shown and choice cards changed, and bar plots on the left counting changed choice cards per reason. Shown and changed shares are nearly equal for every kind.}
  \label{fig:reason-by-kind}
\end{figure}

Figure~\ref{fig:turns-per-session} shows the turn-count distributions by condition: sessions in every condition typically ran two to four user turns (means 3.3--3.8).
Figure~\ref{fig:turn-sidebar-alluvial} traces sidebar use across turns for the 81 \emph{alternatives}-condition sessions. Choices were used most in earlier turns. Forty sessions applied at least one choice on the first turn (the median first-time applying choices happened at turn~1), with smaller waves on later turns as sessions wound down.
We break down the types of choices people engaged with and relate them to the reported intention behind each engagement (Figure~\ref{fig:reason-by-kind}). The four types of choices (value-laden, epistemic, practical, preference) elicited the same rate of engagement proportional to how frequent they were shown. Comparing among choices engaged for different reasons, people who engaged because they disagreed with the model’s response interacted with more epistemic-type choices compared to other types of choices.

\begin{figure}[h]
  \centering
  \includegraphics[width=\linewidth]{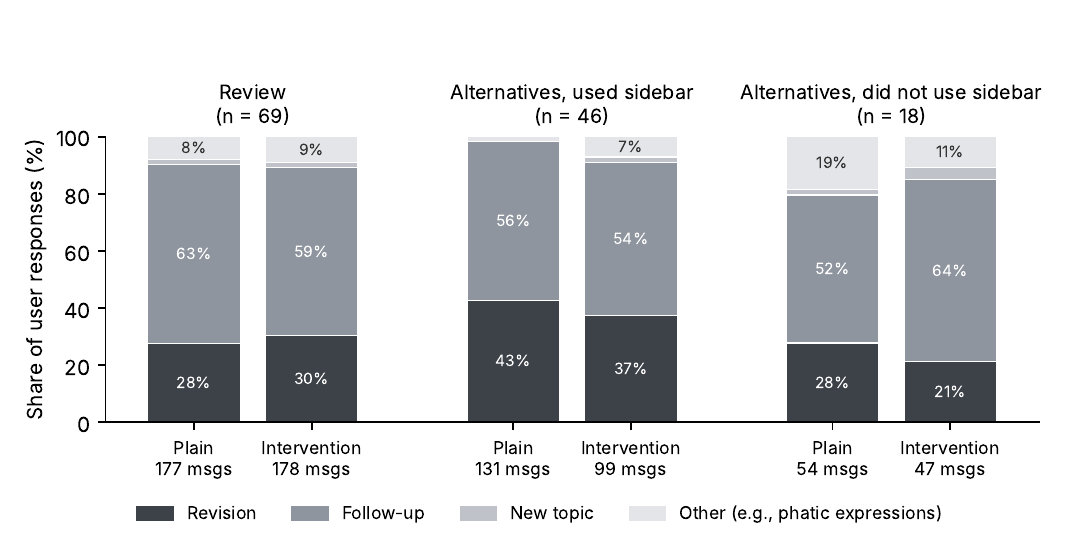}
  \caption{\textbf{Types of user responses after the first message, by session.}}
  \Description{Stacked bars of the share of user responses that are revisions, follow-ups, new topics, or other, in the plain and intervention sessions, for review participants and for alternatives participants who did or did not use the sidebar.}
  \label{fig:response-types}
\end{figure}

We also classified the typed out responses (Figure~\ref{fig:response-types}) into four categories: revision such as disagreement or edits, follow-up such as further specification or building upon the argument, new topic, or other such as phatic expressions. The shares of these categories are similar for the review condition with or without the intervention. Those in the \textit{alternatives} condition that used the sidebar sent fewer messages overall, and the share of revision-type requests is slightly smaller, potentially because the revisions happened through the sidebar instead. Those who did not interact with the sidebar, on the other hand, sent more follow-up and fewer revision type requests when the sidebar was present. We asked participants in the \textit{alternatives} condition why they did not interact with the sidebar. Most reasons were that the default choices were already satisfactory or that they would prefer to describe the changes in their own words.

\end{document}